\documentclass[11pt,a4paper]{article}

\usepackage[a4paper, margin=2.5cm]{geometry}
\usepackage{amsmath,amssymb,amsthm}
\usepackage{booktabs}
\usepackage[font=small]{caption}
\usepackage{hyperref}

\newtheorem{proposition}{Proposition}

\title{An Analytical Smile-Based Approximation to Volatility Swaps under Local Volatility}
\author{Frido Rolloos}

\begin{document}
\maketitle

\begin{abstract}
This note analyses the Rolloos--Arslan zero-vanna approximation to the fair volatility swap strike in local volatility models for short times to maturity. To first order in maturity, the difference between the zero-vanna implied volatility and the fair volatility strike is expressed analytically in terms of the at-the-money implied volatility level, slope and curvature only, with no reference to the local volatility function. Monte Carlo experiments with quadratic local volatility smiles that mimic an equity skew, at maturities of one and three months, show that adding this correction to the zero-vanna implied volatility removes most of the approximation error. We further show that, to first order in maturity, the local volatility strike is an upper bound for the strike in local-stochastic volatility models that reproduce the same vanilla prices.
\end{abstract}

\section{Introduction}
We are interested in the fair strike of a volatility swap with maturity $T$ in local volatility (LV) models. Throughout, interest rates and dividends are zero and, under the risk-neutral measure, the spot follows
\begin{equation}
\mathrm{d}S_t = L(S_t,t)\, S_t\,\mathrm{d}W_t,
\label{eq:intro-local-vol-model}
\end{equation}
where the LV function $L(S,t)$ is a deterministic function of its arguments. At time $t=0$ the fair strike is
\begin{equation}
K_{\mathrm{vol}}(T) = \mathbb{E}_0\left[\sqrt{\frac{1}{T}\int_0^T L^2(S_t,t)\,\mathrm{d}t}\right].
\end{equation}
Unlike a variance swap, a volatility swap involves the expectation of the square root of realised variance. This non-linearity makes the fair volatility strike harder to infer directly from observable option prices, and more often than not Monte Carlo simulation is required.

For pure stochastic volatility (SV) models, Rolloos and Arslan \cite{RolloosArslan2017} proposed to approximate the volatility swap strike by the implied volatility at the strike where the Black--Scholes vanna and volga vanish. Both Greeks are proportional to $d_-$, where
\begin{equation}
d_-(k,T) = \frac{-k - \frac{1}{2}I^2(k,T)\,T}{I(k,T)\sqrt{T}}.
\end{equation}
Here $k = \ln(K/S_0)$ denotes log-moneyness and $I(k,T)$ is the implied volatility (IV) for log-moneyness $k$ and maturity $T$. The zero-vanna strike is characterised by $d_-(k,T)=0$, which is equivalent to the implicit fixed-point relation
\begin{equation}
k_{\mathrm{ZV}} = -\frac{1}{2}I^2(k_{\mathrm{ZV}},T)\,T.
\label{eq:intro-zero-vanna-strike}
\end{equation}
The Rolloos--Arslan approximation then reads
\begin{equation}
K_{\mathrm{vol}}(T) \approx I_{\mathrm{ZV}}(T) := I(k_{\mathrm{ZV}},T).
\label{eq:RA}
\end{equation}
The IV $I_{\mathrm{ZV}}(T)$ is called the zero-vanna implied volatility (ZVIV).

The advantage of the approximation \eqref{eq:RA} is that it can be read directly from the IV smile and requires no knowledge of the parameters of the model generating that smile. Al\`os et al.\ \cite{ARS2021} proved limit theorems for the difference between the ZVIV and the volatility swap strike for SV models, including those driven by fractional noise. The error depends on, among others, the time to maturity, the Hurst parameter and the volatility of volatility. In particular, the error depends on latent model parameters.

In contrast to the SV case, we show in the following sections that if the IV smile is generated by an LV model, then the error between the ZVIV and the fair volatility swap strike as $T\to 0$ can be expressed analytically, to first order in $T$, in terms of the at-the-money (ATM) IV level, skew and convexity only. The application is direct: under the assumption that the smile is generated by an LV process, the fair volatility strike can be approximated accurately from the ZVIV and the ATM IV skew and convexity. In Section~\ref{sec:lsv} we show that for smiles generated by local-stochastic volatility models the LV value is, to first order in $T$, an upper bound for the volatility swap strike.

\section{Preliminaries}
\label{sec:lv}
Consider the local volatility model \eqref{eq:intro-local-vol-model}. Let $x = \ln(S/S_0)$ denote log-spot and $k = \ln(K/S_0)$ denote log-moneyness. Abusing notation slightly, write the instantaneous Dupire local volatility in log-moneyness coordinates as
\begin{equation}
L(k,T) := L(S_0 e^k, T).
\end{equation}
In log-moneyness variables, Dupire's forward PDE \cite{Dupire1994} for call option prices $C(k,T)$ reads
\begin{equation}
\partial_T C(k,T) = \frac{1}{2}L^2(k,T)\bigl(\partial_k^2 C(k,T) - \partial_k C(k,T)\bigr).
\label{eq:dupire_pde}
\end{equation}

Let $I(k,T)$ denote the Black--Scholes implied volatility and $w(k,T) = I^2(k,T)T$ denote total implied variance. Then local variance can be expressed directly in terms of total implied variance \cite{Gatheral2006}:
\begin{equation}
L^2 =
\frac{\partial_T w}
{\left(1 - \frac{k\,\partial_k w}{2w}\right)^2
- \frac{1}{4}\left(\frac{1}{4} + \frac{1}{w}\right)(\partial_k w)^2
+ \frac{1}{2}\partial_k^2 w}.
\label{eq:gatheral_w}
\end{equation}
Differentiating $w(k,T) = I^2(k,T)T$ gives
\[
\partial_T w = I^2 + 2TI\partial_T I, \qquad
\partial_k w = 2TI\partial_k I, \qquad
\partial_k^2 w = 2T\bigl((\partial_k I)^2 + I\partial_k^2 I\bigr).
\]
Substituting these expressions into \eqref{eq:gatheral_w} yields a PDE for the implied volatility:
\begin{equation}
I^2 + 2TI\partial_T I
= L^2 \left[
\left(1 - \frac{k\partial_k I}{I}\right)^2
+ TI\partial_k^2 I
- \frac{1}{4}T^2 I^2 (\partial_k I)^2
\right].
\label{eq:iv_pde_exact}
\end{equation}

\section{Small-time IV expansion}
We seek a perturbative solution of \eqref{eq:iv_pde_exact} for small maturity $T$ by expanding the implied volatility surface in powers of $T$:
\begin{equation}
I(k,T) = I_0(k) + T I_1(k) + \mathcal{O}(T^2),
\label{eq:iv_ansatz}
\end{equation}
where $I_0(k) := I(k,0)$ and $I_1(k) := \partial_T I(k,0)$. Squaring \eqref{eq:iv_ansatz} gives
\begin{equation}
I^2(k,T) = I_0^2(k) + 2T I_0(k)I_1(k) + \mathcal{O}(T^2).
\label{eq:iv_sq_expansion}
\end{equation}

Similarly, expand the local volatility surface in powers of $T$ around $T = 0$:
\begin{equation}
L(k,T) = L_0(k) + T L_1(k) + \mathcal{O}(T^2),
\label{eq:sigma_t_expansion}
\end{equation}
where $L_0(k) := L(k,0)$ and $L_1(k) := \partial_T L(k,0)$. Squaring \eqref{eq:sigma_t_expansion} gives
\begin{equation}
L^2(k,T) = L_0^2(k) + 2T L_0(k)L_1(k) + \mathcal{O}(T^2).
\label{eq:sigma_sq_expansion}
\end{equation}
Throughout this section, primes denote derivatives with respect to log-moneyness $k$, so that $L_0'(k) = \partial_k L_0(k)$, $L_0''(k) = \partial_k^2 L_0(k)$, $I_0'(k) = \partial_k I_0(k)$, and $I_0''(k) = \partial_k^2 I_0(k)$, with at-the-money values at $k=0$ written explicitly as $L_0(0)$, $L_0'(0)$, $L_0''(0)$, $L_1(0)$, $I_0(0)$, $I_0'(0)$, $I_0''(0)$, and $I_1(0)$.

Setting $T = 0$ in \eqref{eq:iv_pde_exact} eliminates all terms carrying explicit factors of $T$ or $T^2$, leaving the leading-order eikonal equation:
\begin{equation}
I_0^2(k) = L_0^2(k) \left(1 - \frac{k I_0'(k)}{I_0(k)}\right)^2.
\end{equation}
Since $I_0(k) > 0$ and $L_0(k) > 0$, taking the positive square root around $k = 0$, rearranging, and integrating from $0$ to $k$ recovers the BBF harmonic-mean formula \cite{BBF2002}:
\begin{equation}
\frac{1}{I_0(k)} = \frac{1}{k} \int_0^k \frac{\mathrm{d}y}{L_0(y)}.
\label{eq:bbf_harmonic}
\end{equation}

To obtain the local Taylor expansion of $I_0(k)$ around $k = 0$, we expand $L_0(k)$ up to second order in $k$:
\begin{equation}
L_0(k) = L_0(0) + k L_0'(0) + \frac{k^2}{2} L_0''(0) + \mathcal{O}(k^3).
\end{equation}
Taking the reciprocal gives
\begin{equation}
\frac{1}{L_0(k)} = \frac{1}{L_0(0)} \left[ 1 - \frac{L_0'(0)}{L_0(0)} k + \left( \frac{L_0'(0)^2}{L_0(0)^2} - \frac{L_0''(0)}{2L_0(0)} \right) k^2 + \mathcal{O}(k^3) \right].
\end{equation}
Integrating term-by-term from $y = 0$ to $y = k$ yields
\begin{equation}
\int_0^k \frac{\mathrm{d}y}{L_0(y)} = \frac{1}{L_0(0)} \left[ k - \frac{L_0'(0)}{2L_0(0)} k^2 + \left( \frac{L_0'(0)^2}{3L_0(0)^2} - \frac{L_0''(0)}{6L_0(0)} \right) k^3 + \mathcal{O}(k^4) \right].
\end{equation}
Dividing by $k$ and inverting gives
\begin{equation}
I_0(k) = L_0(0) + \frac{1}{2}L_0'(0) k + \left( \frac{1}{6}L_0''(0) - \frac{1}{12}\frac{L_0'(0)^2}{L_0(0)} \right) k^2 + \mathcal{O}(k^3).
\label{eq:I0_taylor}
\end{equation}

In particular, evaluating \eqref{eq:I0_taylor} and its derivatives at $k = 0$ yields $I_0(0) = L_0(0)$ together with the classical short-maturity ``$1/2$ rule'' for the skew and curvature of $I_0(k)$ at $k = 0$:
\begin{equation}
I_0'(0) = \frac{1}{2}L_0'(0), \qquad
I_0''(0) = \frac{1}{3} L_0''(0) - \frac{1}{6}\frac{L_0'(0)^2}{L_0(0)}.
\label{eq:I0_derivatives}
\end{equation}

We now substitute the ansatz \eqref{eq:iv_ansatz} into the exact implied-volatility PDE \eqref{eq:iv_pde_exact} and collect terms through order $\mathcal{O}(T)$. First, compute the left-hand side of \eqref{eq:iv_pde_exact}. Using \eqref{eq:iv_sq_expansion} and
\[
\partial_T I(k,T) = I_1(k) + \mathcal{O}(T) \implies 2T I(k,T) \partial_T I(k,T) = 2T I_0(k) I_1(k) + \mathcal{O}(T^2),
\]
the left-hand side expands through order $\mathcal{O}(T)$ as
\begin{equation}
I^2 + 2TI\partial_T I = I_0^2(k) + 4T I_0(k) I_1(k) + \mathcal{O}(T^2).
\label{eq:pde_lhs_T}
\end{equation}

Next, expand the bracketed factor on the right-hand side of \eqref{eq:iv_pde_exact} through order $\mathcal{O}(T)$. Note that the last term $-\frac{1}{4}T^2 I^2 (\partial_k I)^2$ is $\mathcal{O}(T^2)$ and drops out. For the remaining two terms, we have
\begin{align}
\frac{\partial_k I}{I} &= \frac{I_0'(k) + T I_1'(k) + \mathcal{O}(T^2)}{I_0(k)\bigl(1 + T \frac{I_1(k)}{I_0(k)} + \mathcal{O}(T^2)\bigr)} \nonumber \\
&= \frac{I_0'(k)}{I_0(k)} + T \left( \frac{I_1'(k)}{I_0(k)} - \frac{I_0'(k) I_1(k)}{I_0^2(k)} \right) + \mathcal{O}(T^2).
\end{align}
Squaring $1 - \frac{k\partial_k I}{I}$ through order $\mathcal{O}(T)$ gives
\begin{equation}
\left(1 - \frac{k\partial_k I}{I}\right)^2 = \left(1 - \frac{k I_0'(k)}{I_0(k)}\right)^2  - 2kT \left(1 - \frac{k I_0'(k)}{I_0(k)}\right)\left( \frac{I_1'(k)}{I_0(k)} - \frac{I_0'(k) I_1(k)}{I_0^2(k)} \right) + \mathcal{O}(T^2),
\end{equation}
while the curvature term gives
\begin{equation}
T I \partial_k^2 I = T I_0(k) I_0''(k) + \mathcal{O}(T^2).
\end{equation}
Multiplying the bracketed sum by $L^2(k,T) = L_0^2(k) + 2T L_0(k)L_1(k) + \mathcal{O}(T^2)$ and equating the $\mathcal{O}(T)$ coefficients of \eqref{eq:pde_lhs_T} and the right-hand side yields the linear ordinary differential equation for $I_1(k)$:
\begin{align}
4 I_0(k) I_1(k) &= 2 L_0(k)L_1(k) \left(1 - \frac{k I_0'(k)}{I_0(k)}\right)^2 + L_0^2(k) I_0(k) I_0''(k) \nonumber \\
&\quad - 2 k L_0^2(k) \left(1 - \frac{k I_0'(k)}{I_0(k)}\right)\left( \frac{I_1'(k)}{I_0(k)} - \frac{I_0'(k) I_1(k)}{I_0^2(k)} \right).
\label{eq:I1_ode}
\end{align}

To determine the at-the-money term-structure slope $I_1(0)$, we evaluate \eqref{eq:I1_ode} at $k = 0$. Setting $k = 0$ eliminates the entire second line of \eqref{eq:I1_ode}, and simplifies the remaining factors using $I_0(0) = L_0(0)$ and $\left.\bigl(1 - k I_0'(k)/I_0(k)\bigr)\right|_{k=0} = 1$:
\begin{equation}
4 L_0(0) I_1(0) = 2 L_0(0) L_1(0) + L_0^3(0) I_0''(0).
\end{equation}
Dividing both sides by $4L_0(0)$ and substituting $I_0''(0) = \frac{1}{3}L_0''(0) - \frac{1}{6}\frac{L_0'(0)^2}{L_0(0)}$ from \eqref{eq:I0_derivatives} yields
\begin{equation}
I_1(0) = \frac{1}{2}L_1(0) + \frac{1}{4}L_0^2(0) I_0''(0)
= \frac{1}{2}L_1(0) + \frac{1}{12}L_0^2(0) L_0''(0) - \frac{1}{24}L_0(0) L_0'(0)^2.
\label{eq:phi1_local}
\end{equation}

Finally, expanding $I_1(k) = I_1(0) + I_1'(0)k + \mathcal{O}(k^2)$ gives $T I_1(k) = I_1(0)T + \mathcal{O}(kT)$. Substituting \eqref{eq:I0_taylor} and \eqref{eq:phi1_local} into the ansatz \eqref{eq:iv_ansatz} produces the joint near-the-money and short-maturity expansion of Black--Scholes implied volatility:
\begin{align}
I(k,T) ={}& L_0(0) + \frac{1}{2}L_0'(0) k + \left(\frac{1}{6}L_0''(0) - \frac{1}{12}\frac{L_0'(0)^2}{L_0(0)}\right) k^2 \nonumber \\
& + \left(\frac{1}{2}L_1(0) + \frac{1}{12}L_0^2(0)L_0''(0) - \frac{1}{24}L_0(0)L_0'(0)^2\right) T + \mathcal{O}(k^3, kT, T^2).
\label{eq:full_lv_iv}
\end{align}

To obtain the ZVIV expansion from \eqref{eq:full_lv_iv}, first of all note that
\begin{equation*}
I_{ZV}(T) = I(0,T) + k_{ZV} \partial_k I(0,T) + \mathcal{O}(k_{ZV}^2)
\end{equation*}
However, by definition 
$$
k_{ZV} = -\frac12 I_{ZV}^2(T) T = -\frac12 I^2(0,T)T + \mathcal{O}(T^2).
$$
Substituting \eqref{eq:full_lv_iv} into the above expression gives us
$$
k_{ZV} = -\frac12 L_0^2(0) T +  \mathcal{O}(T^2).
$$
Substituting this back into \eqref{eq:full_lv_iv} yields
\begin{equation}
I_{\mathrm{ZV}}(T) = L_0(0) + \left(\frac{1}{2}L_1(0) - \frac{1}{4}L_0^2(0)L_0'(0) + \frac{1}{12}L_0^2(0)L_0''(0) - \frac{1}{24}L_0(0)L_0'(0)^2\right) T + \mathcal{O}(T^2).
\label{eq:full_lv_ivzv}
\end{equation}

\section{Small-time $K_{\mathrm{vol}}$ expansion}
Let $X_t = \ln(S_t/S_0)$ so that $X_0 = 0$. In log-spot coordinates, the instantaneous local volatility is $L(X_t, t) = L(S_0 e^{X_t}, t)$, with inception values at $(0,0)$ given by $L_0(0)$, $L_0'(0) = \partial_x L_0(0)$, $L_0''(0) = \partial_x^2 L_0(0)$, and $L_1(0) = \partial_t L(0,0)$.

By It\^o's lemma applied to \eqref{eq:intro-local-vol-model}, the risk-neutral log-spot dynamics are $\mathrm{d}X_t = -\frac{1}{2}L^2(X_t,t)\,\mathrm{d}t + L(X_t,t)\,\mathrm{d}W_t$. To organise the small-time expansion systematically in terms of a small parameter $\epsilon > 0$, we consider the time-scaled log-spot process, again denoted $X_t$, governed by
\begin{equation}
\mathrm{d}X_t = -\frac{1}{2}\epsilon L^2(X_t,\epsilon t)\,\mathrm{d}t + \sqrt{\epsilon}\,L(X_t,\epsilon t)\,\mathrm{d}W_t, \qquad X_0 = 0,
\label{eq:lv_eps_sde}
\end{equation}
or, in integrated form over $[0,t]$,
\begin{equation}
X_t = -\frac{1}{2}\epsilon \int_0^t L^2(X_s, \epsilon s)\,\mathrm{d}s + \sqrt{\epsilon} \int_0^t L(X_s, \epsilon s)\,\mathrm{d}W_s, \qquad X_0 = 0,
\label{eq:lv_integral_eq}
\end{equation}
together with the normalised realised variance over $[0,T]$:
\begin{equation}
V_T = \frac{1}{T} \int_0^T L^2(X_t, \epsilon t)\,\mathrm{d}t.
\end{equation}

First, expand $X_t$ in powers of $\sqrt{\epsilon}$:
\begin{equation}
X_t = \epsilon^{1/2} X_{1,t} + \epsilon X_{2,t} + \mathcal{O}(\epsilon^{3/2}), \qquad X_{1,0} = X_{2,0} = 0.
\end{equation}
Taylor-expanding $L(X_s, \epsilon s)$ around $(0,0)$ yields
\begin{equation}
L(X_s, \epsilon s)
= L_0(0) + \epsilon^{1/2}L_0'(0) X_{1,s} + \epsilon\left(L_0'(0) X_{2,s} + L_1(0) s + \frac{1}{2}L_0''(0) X_{1,s}^2\right) + \mathcal{O}(\epsilon^{3/2}).
\label{eq:lv_L_taylor}
\end{equation}
Substituting this expansion into \eqref{eq:lv_integral_eq} gives
\begin{align}
\epsilon^{1/2} X_{1,t} + \epsilon X_{2,t} + \mathcal{O}(\epsilon^{3/2})
&= -\frac{1}{2}\epsilon \int_0^t \Bigl(L_0^2(0) + \mathcal{O}(\epsilon^{1/2})\Bigr)\mathrm{d}s \nonumber \\
&\quad + \sqrt{\epsilon} \int_0^t \Bigl(L_0(0) + \epsilon^{1/2}L_0'(0) X_{1,s} + \mathcal{O}(\epsilon)\Bigr)\mathrm{d}W_s.
\end{align}
Matching coefficients of $\epsilon^{1/2}$ and $\epsilon$ on both sides:
\begin{align}
X_{1,t} &= \int_0^t L_0(0)\,\mathrm{d}W_s = L_0(0) W_t, \\
X_{2,t} &= -\frac{1}{2}\int_0^t L_0^2(0)\,\mathrm{d}s + \int_0^t L_0'(0) X_{1,s}\,\mathrm{d}W_s \nonumber \\
&= -\frac{1}{2}L_0^2(0) t + \frac{1}{2}L_0(0)L_0'(0)\bigl(W_t^2 - t\bigr).
\end{align}

Next, squaring \eqref{eq:lv_L_taylor} through order $\epsilon$ gives
\begin{equation}
L^2(X_t, \epsilon t) = L_0^2(0) + \epsilon^{1/2} Y_{1,t} + \epsilon Y_{2,t} + \mathcal{O}(\epsilon^{3/2})
\end{equation}
where
\begin{align}
Y_{1,t} &= 2L_0(0)L_0'(0) X_{1,t} = 2L_0^2(0)L_0'(0) W_t, \\
Y_{2,t} &= 2L_0(0)\left(L_0'(0) X_{2,t} + L_1(0) t + \frac{1}{2}L_0''(0) X_{1,t}^2\right) + L_0'(0)^2 X_{1,t}^2 \nonumber \\
&= 2L_0(0)L_1(0) t - L_0^3(0)L_0'(0) t + L_0^2(0)L_0'(0)^2\bigl(W_t^2 - t\bigr) \nonumber \\
&\quad + \bigl(L_0^3(0)L_0''(0) + L_0^2(0)L_0'(0)^2\bigr) W_t^2.
\end{align}
Integrating over $t \in [0,T]$ and dividing by $T$ gives
\begin{equation}
V_T = V_{0,T} + \epsilon^{1/2} V_{1,T} + \epsilon V_{2,T} + \mathcal{O}(\epsilon^{3/2}),
\end{equation}
where
\begin{equation}
V_{0,T} = L_0^2(0), \qquad
V_{1,T} = \frac{1}{T}\int_0^T Y_{1,t}\,\mathrm{d}t = \frac{2L_0^2(0)L_0'(0)}{T} \int_0^T W_t\,\mathrm{d}t, \qquad
V_{2,T} = \frac{1}{T}\int_0^T Y_{2,t}\,\mathrm{d}t.
\end{equation}

Taking the square root and expanding around $V_{0,T} = L_0^2(0)$ yields
\begin{align}
\sqrt{V_T}
&= \sqrt{V_{0,T}}\left(1 + \frac{\epsilon^{1/2} V_{1,T} + \epsilon V_{2,T}}{2V_{0,T}} - \frac{\epsilon V_{1,T}^2}{8V_{0,T}^2}\right) + \mathcal{O}(\epsilon^{3/2}) \nonumber \\
&= L_0(0) + \frac{\epsilon^{1/2}}{2L_0(0)} V_{1,T} + \epsilon\left(\frac{V_{2,T}}{2L_0(0)} - \frac{V_{1,T}^2}{8L_0^3(0)}\right) + \mathcal{O}(\epsilon^{3/2}).
\end{align}
Taking expectations $\mathbb{E}_0[\cdot]$ and noting that odd-order Brownian terms vanish (so the $\mathcal{O}(\epsilon^{3/2})$ remainder becomes $\mathcal{O}(\epsilon^2)$), we evaluate the required moments using $\mathbb{E}_0[W_t] = 0$, $\mathbb{E}_0[W_t^2] = t$, and $\mathbb{E}_0\!\left[\left(\int_0^T W_t\,\mathrm{d}t\right)^2\right] = \int_0^T \int_0^T \min(t, s)\,\mathrm{d}t\,\mathrm{d}s = \frac{T^3}{3}$:
\begin{align}
\mathbb{E}_0[V_{1,T}] &= 0, \qquad
\mathbb{E}_0[V_{1,T}^2] = \frac{4L_0^4(0)L_0'(0)^2}{T^2} \cdot \frac{T^3}{3} = \frac{4}{3}L_0^4(0)L_0'(0)^2 T, \\
\mathbb{E}_0[V_{2,T}] &= \left(L_0(0)L_1(0) - \frac{1}{2}L_0^3(0)L_0'(0) + \frac{1}{2}L_0^3(0)L_0''(0) + \frac{1}{2}L_0^2(0)L_0'(0)^2\right)T.
\end{align}
Substituting these moments into $K_{\mathrm{vol}}^{(\epsilon)}(T) = \mathbb{E}_0[\sqrt{V_T}]$ gives
\begin{align}
K_{\mathrm{vol}}^{(\epsilon)}(T)
&= L_0(0) + \epsilon\left(\frac{\mathbb{E}_0[V_{2,T}]}{2L_0(0)} - \frac{\mathbb{E}_0[V_{1,T}^2]}{8L_0^3(0)}\right) + \mathcal{O}(\epsilon^2) \nonumber \\
&= L_0(0) + \epsilon\left(
\frac{1}{2}L_1(0)
- \frac{1}{4}L_0^2(0)L_0'(0)
+ \frac{1}{4}L_0^2(0)L_0''(0)
+ \frac{1}{12}L_0(0)L_0'(0)^2
\right)T + \mathcal{O}(\epsilon^2).
\end{align}
Setting $\epsilon = 1$ (so that the small-time scaling is carried by $T$) directly yields the short-maturity expansion of the fair volatility-swap strike:
\begin{equation}
K_{\mathrm{vol}}(T)
= L_0(0) + \left(
\frac{1}{2}L_1(0)
- \frac{1}{4}L_0^2(0)L_0'(0)
+ \frac{1}{4}L_0^2(0)L_0''(0)
+ \frac{1}{12}L_0(0)L_0'(0)^2
\right)T + \mathcal{O}(T^2).
\label{eq:kvol_lv}
\end{equation}

\section{The difference between $I_{ZV}$ and $K_\mathrm{vol}$}
By making use of expressions \eqref{eq:kvol_lv} and \eqref{eq:full_lv_ivzv} we obtain
\begin{equation}
K_{\mathrm{vol}}(T) = I_{\mathrm{ZV}}(T) + \left(\frac{1}{6}L_0^2(0)L_0''(0) + \frac{1}{8}L_0(0)L_0'(0)^2\right)T
+ \mathcal{O}(T^2).
\label{eq:zviv-error}
\end{equation}
The same expansion holds whether $I_{\mathrm{ZV}}(T)$ is evaluated at the exact zero-vanna strike or at its leading-order approximation, since the two values differ by $\mathcal{O}(T^2)$.

Because the local-volatility derivatives at inception are linked to the short-maturity ATM implied-volatility slope and convexity via \eqref{eq:I0_derivatives}, we can invert those relations using $\partial_k I(0,T) = I_0'(0) + \mathcal{O}(T)$ and $\partial_k^2 I(0,T) = I_0''(0) + \mathcal{O}(T)$ to obtain
\begin{equation}
L_0'(0) = 2\,\partial_k I(0,T) + \mathcal{O}(T),
\qquad
L_0''(0) = 3\,\partial_k^2 I(0,T) + \frac{2\bigl(\partial_k I(0,T)\bigr)^2}{L_0(0)} + \mathcal{O}(T).
\end{equation}
Substituting these expressions into \eqref{eq:zviv-error} and noting that $L_0(0) = I(0,T) + \mathcal{O}(T)$ yields
\begin{equation}
\frac{1}{6}L_0^2(0)L_0''(0) + \frac{1}{8}L_0(0)L_0'(0)^2
= \frac{1}{2}I^2(0,T)\,\partial_k^2 I(0,T) + \frac{5}{6}I(0,T)\bigl(\partial_k I(0,T)\bigr)^2 + \mathcal{O}(T).
\end{equation}

Rearranging \eqref{eq:zviv-error} therefore expresses the fair volatility-swap strike through order $T$ solely in terms of observable implied-volatility quantities:
\begin{equation}
K_{\mathrm{vol}}(T) = I_{\mathrm{ZV}}(T) + \left[ \frac{1}{2}I^2(0,T)\,\partial_k^2 I(0,T) + \frac{5}{6}I(0,T)\bigl(\partial_k I(0,T)\bigr)^2 \right] T
+ \mathcal{O}(T^2).
\label{eq:kvol_model_free}
\end{equation}

Since $k_{\mathrm{ZV}}=-\frac{1}{2}L_0^2(0)T+\mathcal{O}(T^2)$ and the smile slope is $\mathcal{O}(1)$, we have $I_{\mathrm{ZV}}(T)=I(0,T)-\frac{1}{2}I^2(0,T)\,\partial_k I(0,T)\,T+\mathcal{O}(T^2)$. Equation \eqref{eq:kvol_model_free} can therefore equivalently be written in terms of the at-the-money implied volatility, its slope, and its curvature alone:
\begin{equation}
K_{\mathrm{vol}}(T)
= I(0,T)
+ \biggl[ -\frac{1}{2}I^2(0,T)\,\partial_k I(0,T) + \frac{1}{2}I^2(0,T)\,\partial_k^2 I(0,T) + \frac{5}{6}I(0,T)\bigl(\partial_k I(0,T)\bigr)^2 \biggr] T
+ \mathcal{O}(T^2).
\label{eq:kvol_model_free_atm}
\end{equation}

\section{Numerical examples}
\label{sec:num}

\subsection{The quadratic local volatility model}
We specialise the general results to a time-homogeneous quadratic local volatility model,
\begin{equation}
\mathrm{d}S_t = L\bigl(\ln(S_t/S_0)\bigr) S_t\,\mathrm{d}W_t,
\qquad
L(x) = c_0 + c_1 x + c_2 x^2,
\label{eq:quad_lv_def}
\end{equation}
where $c_0 > 0$ sets the initial spot volatility and $c_1, c_2$ govern the slope and curvature of the local volatility function. The function $L$ is positive for all $x$ if $c_2 > c_1^2/(4c_0)$. The inception values are
\begin{equation}
L_0(0) = c_0, \qquad
L_0'(0) = c_1, \qquad
L_0''(0) = 2c_2, \qquad
L_1(0) = 0.
\label{eq:quad_derivs}
\end{equation}
Substituting \eqref{eq:quad_derivs} into \eqref{eq:full_lv_iv} gives the IV surface
\begin{align}
I(k,T) ={}& c_0 + \frac{1}{2} c_1 k + \left(\frac{1}{3} c_2 - \frac{c_1^2}{12 c_0}\right) k^2
 + \left(\frac{1}{6} c_0^2 c_2 - \frac{1}{24} c_0 c_1^2\right) T + \mathcal{O}(k^3, kT, T^2).
\label{eq:quad_iv}
\end{align}
Evaluating \eqref{eq:quad_iv} at the leading-order zero-vanna strike $k_{\mathrm{ZV}}^{(1)} = -\frac{1}{2} c_0^2 T$, and using \eqref{eq:kvol_lv}, gives
\begin{align}
I_{\mathrm{ZV}}(T) &= c_0 + \left(-\frac{1}{4} c_0^2 c_1 + \frac{1}{6} c_0^2 c_2 - \frac{1}{24} c_0 c_1^2\right) T + \mathcal{O}(T^2),
\label{eq:quad_zviv}\\
K_{\mathrm{vol}}(T) &= c_0 + \left(-\frac{1}{4} c_0^2 c_1 + \frac{1}{2} c_0^2 c_2 + \frac{1}{12} c_0 c_1^2\right) T + \mathcal{O}(T^2).
\label{eq:quad_kvol}
\end{align}
The linear-skew term $-\frac{1}{4} c_0^2 c_1 T$ cancels in the difference,
\begin{equation}
I_{\mathrm{ZV}}(T) - K_{\mathrm{vol}}(T)
= -\left(\frac{1}{3} c_0^2 c_2 + \frac{1}{8} c_0 c_1^2\right) T + \mathcal{O}(T^2),
\label{eq:quad_error}
\end{equation}
in agreement with the general error formula \eqref{eq:zviv-error}.

\subsection{Parameters mimicking an equity skew}
Equity index smiles typically show a negative ATM skew and positive convexity. We therefore take $c_1<0$ and $c_2>0$, with an initial volatility of $20\%$, and consider three scenarios of increasing skew, listed in Table~\ref{tab:params}. Since the short-maturity ATM skew is $c_1/2$, the scenarios correspond to skews of approximately $-0.2$, $-0.3$ and $-0.4$. In all cases the positivity condition $c_2 > c_1^2/(4c_0)$ holds.

\begin{table}[ht]
\centering
\caption{Model parameters. In all scenarios $S_0=100$, $r=q=0$ and $c_0=0.20$. The last two columns are the leading-order ATM IV skew $\tfrac12 c_1$ and curvature $\tfrac23 c_2-\tfrac{c_1^2}{6c_0}$.}
\label{tab:params}
\begin{tabular}{lrrrr}
\toprule
Scenario & $c_1$ & $c_2$ & ATM skew & ATM curvature\\
\midrule
A (mild skew) & $-0.4$ & $0.4$ & $-0.20$ & $0.133$\\
B (medium skew) & $-0.6$ & $0.8$ & $-0.30$ & $0.233$\\
C (steep skew) & $-0.8$ & $1.2$ & $-0.40$ & $0.267$\\
\bottomrule
\end{tabular}
\end{table}

Table~\ref{tab:smile} shows the resulting smiles. The IV decreases from low to high strikes over the range shown, and the spread between the $90\%$ and $110\%$ strikes ranges from about four volatility points in scenario~A to about eight in scenario~C.

\begin{table}[ht]
\centering
\caption{Implied volatilities (\%) by strike $K/S_0$, from Monte Carlo ($5\times10^5$ antithetic pairs).}
\label{tab:smile}
\begin{tabular}{llrrrrr}
\toprule
Scenario & $T$ & $90\%$ & $95\%$ & $100\%$ & $105\%$ & $110\%$\\
\midrule
A & 1M & 22.18 & 21.06 & 20.01 & 19.05 & 18.17 \\
A & 3M & 22.21 & 21.07 & 20.03 & 19.07 & 18.19 \\
\addlinespace
B & 1M & 23.29 & 21.59 & 20.02 & 18.58 & 17.28 \\
B & 3M & 23.33 & 21.62 & 20.05 & 18.62 & 17.31 \\
\addlinespace
C & 1M & 24.36 & 22.11 & 20.02 & 18.10 & 16.35 \\
C & 3M & 24.41 & 22.15 & 20.06 & 18.14 & 16.39 \\
\bottomrule
\end{tabular}
\end{table}

\subsection{Monte Carlo set-up}
We consider maturities of one month ($T=1/12$) and three months ($T=1/4$). The log-spot is simulated with a weak-order-one Milstein scheme using $2\times10^6$ antithetic pairs of paths and $200$ and $500$ time steps respectively, so that $\Delta t\le 5\times10^{-4}$. The integrated variance is computed with the trapezoidal rule. Option prices are obtained with a control variate, namely the same payoff in a Black--Scholes model with volatility $c_0$ driven by the same Brownian increments. To keep the volatility bounded, $x$ is clamped to $[-1,1]$ inside $L(x)$; the fraction of paths reaching this bound is at most $0.1\%$.

The ZVIV is found by pricing $15$ puts on a grid of log-strikes $k\in[\min(-0.02,\,-1.25\,c_0^2T),\,0]$ and solving \eqref{eq:intro-zero-vanna-strike} by monotone interpolation. The ATM level, skew and curvature are obtained from a least-squares quadratic fit to the IVs at $11$ equally spaced log-strikes in $[-w,w]$, with $w=\min(c_0\sqrt{T},\,0.1)$. These three numbers, together with the ZVIV, are the only inputs to the observable approximations below.

\subsection{Results}
Table~\ref{tab:mc} reports the Monte Carlo estimates. The fair volatility strike lies above the ZVIV in every case, and the fitted skews agree closely with the leading-order values $c_1/2$.

\begin{table}[ht]
\centering
\caption{Monte Carlo results. Volatilities are in percent. Monte Carlo standard errors are in parentheses: in volatility basis points (1\,bp $=0.01$ volatility points) for volatilities, and in the units of the quantity itself for the skew and curvature.}
\label{tab:mc}
\small
\setlength{\tabcolsep}{4pt}
\begin{tabular}{llrrrrr}
\toprule
Sc. & $T$ & $K_{\mathrm{vol}}$ & $I_{\mathrm{ZV}}$ & $I(0,T)$ & $\partial_k I(0,T)$ & $\partial_k^2 I(0,T)$\\
\midrule
A & 1M & 20.125 (0.01) & 20.045 (0.07) & 20.010 (0.02) & $-0.2000$ (0.0001) & 0.132 (0.001) \\
A & 3M & 20.389 (0.04) & 20.133 (0.12) & 20.032 (0.04) & $-0.1999$ (0.0001) & 0.135 (0.001) \\
\addlinespace
B & 1M & 20.242 (0.03) & 20.066 (0.11) & 20.017 (0.04) & $-0.2995$ (0.0002) & 0.237 (0.002) \\
B & 3M & 20.792 (0.10) & 20.212 (0.24) & 20.057 (0.11) & $-0.2997$ (0.0002) & 0.237 (0.001) \\
\addlinespace
C & 1M & 20.376 (0.05) & 20.087 (0.17) & 20.020 (0.07) & $-0.3997$ (0.0002) & 0.272 (0.003) \\
C & 3M & 21.310 (0.20) & 20.270 (0.37) & 20.064 (0.19) & $-0.3993$ (0.0003) & 0.277 (0.003) \\
\bottomrule
\end{tabular}
\end{table}

The main practical question is how well $K_{\mathrm{vol}}$ can be recovered from the smile alone. Table~\ref{tab:approx} compares the Monte Carlo strike with the corrected ZVIV \eqref{eq:kvol_model_free} and the ATM-only formula \eqref{eq:kvol_model_free_atm}, both evaluated with the smile quantities of Table~\ref{tab:mc}. At one month both formulas are within $2.2$\,bp of Monte Carlo. At three months the difference grows with the skew, reaching about $24$\,bp in scenario~C.

\begin{table}[ht]
\centering
\caption{Volatility swap strike (\%) from Monte Carlo and from the two smile-based formulas. Monte Carlo standard errors, in volatility basis points, are in parentheses. They measure sampling error only, not the error of the formulas.}
\label{tab:approx}
\small
\begin{tabular}{llrrr}
\toprule
Sc. & $T$ & $K_{\mathrm{vol}}$ (MC) & \eqref{eq:kvol_model_free} & \eqref{eq:kvol_model_free_atm}\\
\midrule
A & 1M & 20.125 (0.01) & 20.122 (0.06) & 20.122 (0.02) \\
A & 3M & 20.389 (0.04) & 20.368 (0.12) & 20.367 (0.05) \\
\addlinespace
B & 1M & 20.242 (0.03) & 20.231 (0.10) & 20.231 (0.04) \\
B & 3M & 20.792 (0.10) & 20.706 (0.25) & 20.702 (0.14) \\
\addlinespace
C & 1M & 20.376 (0.05) & 20.355 (0.16) & 20.354 (0.07) \\
C & 3M & 21.310 (0.20) & 21.076 (0.42) & 21.071 (0.28) \\
\bottomrule
\end{tabular}
\end{table}

Three observations follow.
\begin{itemize}
\item The ZVIV is a better proxy than the ATM IV, but it systematically underestimates $K_{\mathrm{vol}}$: by $8$--$29$\,bp at one month and $26$--$104$\,bp at three months.
\item Adding the skew and convexity correction reduces the error to at most $2.1$\,bp at one month. At three months the error is $2$\,bp, $9$\,bp and $23$\,bp in scenarios A, B and C, a reduction by a factor of between four and twelve relative to the uncorrected ZVIV.
\item The remaining error grows roughly as $T^2$ between the two maturities, consistent with the $\mathcal{O}(T^2)$ remainder in \eqref{eq:kvol_model_free}, and it increases with the steepness of the skew. The ATM-only formula is almost as accurate as the corrected ZVIV and does not require solving for the zero-vanna strike.
\end{itemize}

As numerical checks, the ZVIVs were compared with a finite-difference solution of \eqref{eq:dupire_pde} and agree to within $0.4$\,bp. For scenario~C at three months, halving the time step changes $K_{\mathrm{vol}}$ by less than $0.5$\,bp and widening the clamp to $[-1.5,1.5]$ changes it by about $1.2$\,bp.

\section{Local volatility as a short-maturity upper bound}
\label{sec:lsv}
The results above assume that the smile is generated by an LV model. We now show what the LV value of the volatility swap strike represents when the smile is instead generated by a local-stochastic volatility (LSV) model. Let
\begin{align}
\mathrm{d}S_t &= \Sigma_t S_t\,\mathrm{d}W_t, \qquad \Sigma_t = \sigma_t\,\ell(X_t,t), \qquad X_t=\ln(S_t/S_0), \nonumber\\
\mathrm{d}\sigma_t &= a(\sigma_t)\,\mathrm{d}t + b(\sigma_t)\left(\rho\,\mathrm{d}W_t + \sqrt{1-\rho^2}\,\mathrm{d}W_t^{\perp}\right),
\label{eq:lsv_model}
\end{align}
where $W$ and $W^{\perp}$ are independent Brownian motions, $\ell(0,0)=1$ and $|\rho|\le 1$. The LV model calibrated to the same vanilla prices has local variance
\begin{equation}
f(x,t) := L^2(S_0e^x,t) = \mathbb{E}_0\left[\Sigma_t^2 \,\middle|\, X_t=x\right],
\label{eq:projection}
\end{equation}
and, by Gy\"ongy's theorem \cite{Gyongy1986,Dupire1994}, the same marginal distributions of $X_t$ as the LSV model. The two models therefore have the same implied volatility surface, and in particular the same $I_{\mathrm{ZV}}(T)$, $I(0,T)$ and ATM skew and curvature.

We assume that $\Sigma$ is bounded and bounded away from zero, that $\ell$, $a$ and $b$ are smooth with bounded derivatives, and that $f$ is continuously differentiable in $t$ and twice continuously differentiable in $x$ with bounded derivatives. The regularity of the projection $f$ is an assumption which we do not prove here.

\begin{proposition}
\label{prop:bound}
Under the above assumptions, as $T\to 0$,
\begin{equation}
K_{\mathrm{vol}}^{\mathrm{LV}}(T) - K_{\mathrm{vol}}^{\mathrm{LSV}}(T)
= \frac{(1-\rho^2)\,b_0^2}{6\sigma_0}\,T + o(T),
\qquad b_0 := b(\sigma_0).
\label{eq:lv_lsv_gap}
\end{equation}
\end{proposition}

\begin{proof}
For either model let $V_T$ be the realised variance divided by $T$. Since the marginals of $X_t$ coincide, \eqref{eq:projection} and the tower property give
\[
\mathbb{E}_0\bigl[V_T^{\mathrm{LV}}\bigr]
= \frac1T\int_0^T \mathbb{E}_0\bigl[f(X_t,t)\bigr]\mathrm{d}t
= \mathbb{E}_0\bigl[V_T^{\mathrm{LSV}}\bigr] =: m_T,
\]
where the expectation of $f(X_t,t)$ is the same under both models, and $m_T=\sigma_0^2+\mathcal{O}(T)$. Expanding $\sqrt{V_T}$ about $m_T$, and using $\mathbb{E}_0|V_T-m_T|^3=\mathcal{O}(T^{3/2})$, gives in both models
\begin{equation}
K_{\mathrm{vol}}(T) = \sqrt{m_T} - \frac{\mathrm{Var}(V_T)}{8\,m_T^{3/2}} + \mathcal{O}(T^{3/2}).
\label{eq:sqrt_expansion}
\end{equation}
Consequently, to the order considered, only the variances of $V_T$ differ.

In the LSV model, It\^o's lemma applied to $\Sigma_t^2$ gives
\begin{equation}
\Sigma_t^2 = \sigma_0^2 + g\,W_t + h\,W_t^{\perp} + R_t, \qquad \mathbb{E}_0[R_t^2]=\mathcal{O}(t^2),
\label{eq:sigma_lsv_small_t}
\end{equation}
where
\[
g = 2\sigma_0\bigl(\sigma_0^2\,\partial_x\ell(0,0) + \rho\, b_0\bigr), \qquad h = 2\sigma_0 b_0\sqrt{1-\rho^2}.
\]
Using $\mathrm{Var}\bigl(\int_0^T W_t\,\mathrm{d}t\bigr)=T^3/3$, it follows that
\begin{equation}
\mathrm{Var}\bigl(V_T^{\mathrm{LSV}}\bigr) = \frac{g^2+h^2}{3}\,T + o(T).
\label{eq:var_lsv}
\end{equation}

For the LV model we need $\partial_x f(0,0)$. By the tower property, $\mathrm{Cov}\bigl(f(X_t,t),X_t\bigr)=\mathrm{Cov}\bigl(\Sigma_t^2,X_t\bigr)$ in the LSV model. Since $X_t=\sigma_0W_t+R^X_t$ with $\mathbb{E}_0[(R^X_t)^2]=\mathcal{O}(t^2)$, the right-hand side equals $g\,\sigma_0 t + o(t)$. A Taylor expansion of $f$ in $x$ shows that the left-hand side equals $\partial_x f(0,0)\,\sigma_0^2 t + o(t)$. Hence
\begin{equation}
\partial_x f(0,0) = \frac{g}{\sigma_0}.
\label{eq:f_slope}
\end{equation}
In the LV model $X_t=\sigma_0W_t+R^X_t$ as well, with a remainder of the same order, so that $f(X_t,t)=\sigma_0^2+g\,W_t+R^f_t$ with $\mathbb{E}_0[(R^f_t)^2]=\mathcal{O}(t^2)$. Therefore
\begin{equation}
\mathrm{Var}\bigl(V_T^{\mathrm{LV}}\bigr) = \frac{g^2}{3}\,T + o(T).
\label{eq:var_lv}
\end{equation}
Substituting \eqref{eq:var_lsv} and \eqref{eq:var_lv} into \eqref{eq:sqrt_expansion} and subtracting yields
\[
K_{\mathrm{vol}}^{\mathrm{LV}}(T) - K_{\mathrm{vol}}^{\mathrm{LSV}}(T)
= \frac{h^2}{24\,\sigma_0^3}\,T + o(T)
= \frac{(1-\rho^2)\,b_0^2}{6\sigma_0}\,T + o(T). \qedhere
\]
\end{proof}

The right-hand side of \eqref{eq:lv_lsv_gap} is never negative. To first order in $T$, the LV volatility swap strike is therefore an upper bound for the strike in any LSV model of the form \eqref{eq:lsv_model} that reproduces the same vanilla prices. The gap arises from the part of the variance shocks that is not explained by the spot: conditioning on $X_t$ in \eqref{eq:projection} removes the component driven by $W^{\perp}$ and so reduces the variance of realised variance. The gap vanishes at this order if $|\rho|=1$ or $b_0=0$.

If $f$ is smooth enough for the LV expansions of the previous sections to apply, combining Proposition~\ref{prop:bound} with \eqref{eq:kvol_model_free} gives
\begin{equation}
K_{\mathrm{vol}}^{\mathrm{LSV}}(T) = I_{\mathrm{ZV}}(T)
+ \left[ \frac{1}{2}I^2(0,T)\,\partial_k^2 I(0,T) + \frac{5}{6}I(0,T)\bigl(\partial_k I(0,T)\bigr)^2 - \frac{(1-\rho^2)\,b_0^2}{6\sigma_0} \right] T
+ o(T).
\label{eq:kvol_lsv_observable}
\end{equation}
The first two terms in brackets can be read from the smile, whereas the last depends on the parameters of the volatility process. Its sign, however, is known. For lognormal volatility of volatility, $b(\sigma)=\alpha\sigma$, the gap is $(1-\rho^2)\alpha^2\sigma_0T/6$. For example, $\sigma_0=0.2$, $\alpha=1$, $\rho=-0.7$ and $T=1/4$ give a first-order gap of about $43$\,bp.

We stress that the bound is a short-maturity statement. It should not be read as an ordering valid for all maturities: the related conjecture that LV minimises the value of options on realised variance, among models with the same vanilla prices, does not hold in general \cite{BFS2011}. When the first-order gap vanishes, for instance when $|\rho|=1$, the sign of the difference is determined by higher-order terms.

\section{Conclusion}
\label{sec:concl}
We have derived the short-maturity behaviour of the Rolloos--Arslan zero-vanna approximation in local volatility models. Comparing this with a small-time expansion of the fair volatility swap strike shows that the difference between the zero-vanna strike and the fair volatility swap strike can be written entirely in terms of the ATM IV level, skew and convexity:
$$
K_{\mathrm{vol}}(T) - I_{\mathrm{ZV}}(T) = \left[ \frac{1}{2}I^2(0,T)\,\partial_k^2 I(0,T) + \frac{5}{6}I(0,T)\bigl(\partial_k I(0,T)\bigr)^2 \right] T
+ \mathcal{O}(T^2).
$$
The above expression can equally be written in terms of ATM IV quantities only:
$$
K_{\mathrm{vol}}(T)- I(0,T) = \biggl[ -\frac{1}{2}I^2(0,T)\,\partial_k I(0,T) + \frac{1}{2}I^2(0,T)\,\partial_k^2 I(0,T) + \frac{5}{6}I(0,T)\bigl(\partial_k I(0,T)\bigr)^2 \biggr] T
+ \mathcal{O}(T^2).
$$
In quadratic local volatility examples with equity-like skews, numerical examples have shown that the resulting correction reduces the error of the ZVIV from as much as $29$\,bp to about $2$\,bp at one month, and from as much as $104$\,bp to at most $23$\,bp at three months.

If the same smile is instead generated by a local-stochastic volatility model, the volatility swap strike is lower than the local volatility value by $(1-\rho^2)b_0^2\,T/(6\sigma_0)$ to first order. The local volatility formula is therefore a short-maturity upper bound, rather than an estimate, for the strike under such models.

\end{document}